# Where entanglement becomes information: spatial maps of the entanglement entropy

Ivan P. Christov

Physics Department, Sofia University, 1164 Sofia, Bulgaria

## Abstract

A global entanglement entropy does not distinguish between correlations that remain quantum within a conditional state and those that become information about where a particle is found. We show that dividing the coordinate of one particle into strips induces an effective, state-dependent measurement on its partner, in which each strip selects an ensemble of whole marginal waves without restricting their spatial support. The strip density matrices average to the reduced density matrix, and, for a pure global state, its entropy splits exactly into the average entanglement retained by the conditional states and the Holevo information carried by the strip label, yielding two complementary spatial maps. The construction applies to any number of particles and bounds the information map by the correlations in the joint position density. It also shows that a strip entropy far above the global value requires a rarely visited strip in which weakly occupied natural orbitals carry a large local weight. A stretched molecule and electron–photon scattering illustrate two contrasting behaviours, spatial conditioning that mostly identifies which nucleus holds the partner, and conditioning that retains and locally concentrates entanglement. The maps are experimentally accessible in principle through atom-pair imaging, which gives the full maps for a nodeless real ground state, and through heralding photon pairs with a graded filter on one photon. The framework thus gives a precise meaning to spatially resolved entanglement and clarifies what local entropy maps reveal and what they do not.

# 1. Introduction

Entanglement entropies compress the correlations of a many-body state into a single number. In systems whose structure varies in space, such as molecules, lattices with defects or atoms emitting light, it is natural to ask where the entanglement resides. Several spatially resolved constructions exist. The entanglement contour distributes the entropy of a subsystem over its sites [1], symmetry-resolved entanglement divides it among charge sectors [2], and the localizable entanglement and the entanglement of assistance concentrate it by measurements on third parties [3, 4].

A different route uses the walkers of time-dependent quantum Monte Carlo [5, 6], where averaging the projectors on the guide waves of the walkers within a region of space gives a local density matrix. For the two electrons of a one-dimensional hydrogen molecule, with square regions along the diagonal of the configuration space, the local linear entropy was found to peak between the nuclei [7]. With strips along the coordinate of one particle, the same construction mapped entanglement islands in lattices with defects [8]. Such strips were used to test the ensembles of marginal waves, the one-body waves of a particle for given positions of the others [9], where it was found that the regions of enhanced entanglement entropy correspond to an increased diversity of the marginal wave functions, reflected in their Gram matrix. These concepts were next applied to locate the entanglement between an atom and the photon it scatters [10], where the strip entropy of the electron was found to be smallest at the nucleus and to grow with the distance from it, into regions where the electron is rarely found. Since a sparsely populated region contributes little to any average, this raises the question whether such large local values are a property of the state or of the construction, and how the strip entropies are related to the global entanglement entropy.

The strip density matrices average to the reduced density matrix for any division into strips, and the decomposition of the entropy of a mixture into the average entropy of its members and the Holevo quantity [11, 12, 13] then divides the global entanglement entropy exactly among the strips. Each strip carries an entanglement, the entropy of a pure state obtained by a local filter on the other particles, and an information, the relative entropy of the strip state to the reduced one. These identities are standard, since every generalized measurement on the other particles decomposes the reduced density matrix into such an ensemble [14, 15], and known results on local operations [16, 17] and on the monotonicity of the relative entropy [18, 19] bound both parts strip by strip. What distinguishes the strips from a general measurement is that their filter is not chosen but given by the state itself, as the probability that the particle lies in the strip for each position of the other particles. The two parts then become maps in space, of where the entanglement is retained and of where it is turned into information. We show that these maps separate two physically different situations which a single global number cannot distinguish. In a stretched molecule the strips convert the entanglement of the two electrons into information about the nucleus at which the other electron is found, while for an electron and the photon it scatters, they keep the entanglement and concentrate it, with little information about the position of the photon. Pairs of atoms can now be imaged one by one in double wells and tweezers [20, 21], and photon pairs can be filtered in space [22], so that the quantities which determine the maps are within experimental reach.

## 2. Strip density matrices

We consider two particles in a pure state $\Psi\left(x_i, x_j\right)$ normalized to one, where $x_i$ is the coordinate of the particle whose position defines the strips, particle $i$, and $x_j$ is the coordinate of the other particle, its partner. For $N$ particles $x_j$ collects the coordinates of the other $N-1$ particles, which together form the partner, and the relations below hold unchanged. The coordinates may also be vectors, so that in two or three dimensions a strip becomes a cell of the coordinates of particle $i$, and all relations below hold without change. For a mixed state, as at finite temperature or for a system coupled to surroundings that are not included, the decomposition derived below still holds, but the global and the strip entropies then contain classical mixing and no longer measure entanglement. The probability densities of particle $i$ and of the partner are $n_i\left(x\right) = \int |\Psi\left(x, x_j\right)|^2 \, dx_j$ and $n_j\left(x_j\right) = \int |\Psi\left(x, x_j\right)|^2 \, dx$, and the reduced density matrix of particle $i$ is

$$\rho_i\left(x, x'\right) = \int \Psi\left(x, x_j\right) \Psi^*\left(x', x_j\right) dx_j \tag{1}$$

The wave function at the partner position $x_j$, normalized, $\psi(x|x_j) = \Psi\left(x, x_j\right) / n_j(x_j)^{1/2}$, is a correlated one-body wave of particle $i$. As in Ref. [9] we call such one-body waves marginal waves, a term which also covers the guide waves of time-dependent quantum Monte Carlo, and we call $\psi(x|x_j)$ the exact marginal wave where the distinction matters. An ensemble of $M$ walkers samples $|\Psi|^2$, walker $k$ carrying the positions $\left(x_i^k, x_j^k\right)$ of all particles. A strip $m$ is a range of the coordinate of particle $i$ which contains $M_m$ walkers, and its density matrix is the average of the projectors on the marginal waves of these walkers [8, 9],

$$\rho_m\left(x, x'\right) = \frac{1}{M_m} \sum_{k \in m} \psi(x|x_j^k) \psi^*(x'|x_j^k) \tag{2}$$

with the strip probability $P_m = M_m / M$. The strip selects which marginal waves enter the average but does not restrict them, and each marginal wave extends over the whole coordinate of particle $i$ [8, 9]. This distinguishes the strips we use from cutting the wave function to a range of its coordinate [23, 24]. The entanglement of the cut state vanishes as the range shrinks to a point, while the strip entropy tends to a finite limit (see property (d) of Section 3). For many walkers the partner positions in strip $m$ follow the conditional density $p_m\left(x_j\right) = P_m^{-1} \int_m |\Psi\left(x, x_j\right)|^2 \, dx$, and

$$\rho_m\left(x, x'\right) = \int p_m\left(x_j\right) \psi(x|x_j) \psi^*(x'|x_j) \, dx_j \tag{3}$$

The integral runs over the coordinates of all other particles. For two particles in low dimensions it can be evaluated on a grid, while for more particles, where it becomes high-dimensional, it is replaced by the Monte Carlo sum of Eq. (2), with walkers sampled from $|\Psi|^2$ or carrying the guide waves of time-dependent quantum Monte Carlo as marginal waves [9]. In neither case is a wave function cut, since the strip only decides with which weight each whole marginal wave enters the average. The transition from Eq. (3) back to Eq. (2) can be considered as a version of the widespread technique of evaluating multi-dimensional integrals using Monte Carlo sampling.

Figure 1 pictures the construction for the two systems studied below, two opposite-spin electrons of a one-dimensional model molecule (a) [9] and an electron of a one-dimensional atom driven by a short pulse together with the photon it scatters into a waveguide (b) [10]. The blue dots are walkers that sample $|\Psi|^2$, shown as the yellow map on a logarithmic scale, and the shaded band is a strip, which collects the walkers whose particle $i$ lies in a range of its coordinate, shown as red dots. Each of these walkers carries a marginal wave of particle $i$, which extends over the whole coordinate of particle $i$, far beyond the band. In Figure 1a particle $i$ is electron 2, with the coordinate $x_2$, and its partner is electron 1, with the coordinate $x_1$. In Figure 1b particle $i$ is the electron, with the coordinate $y$, and its partner is the photon, with the coordinate $x$.

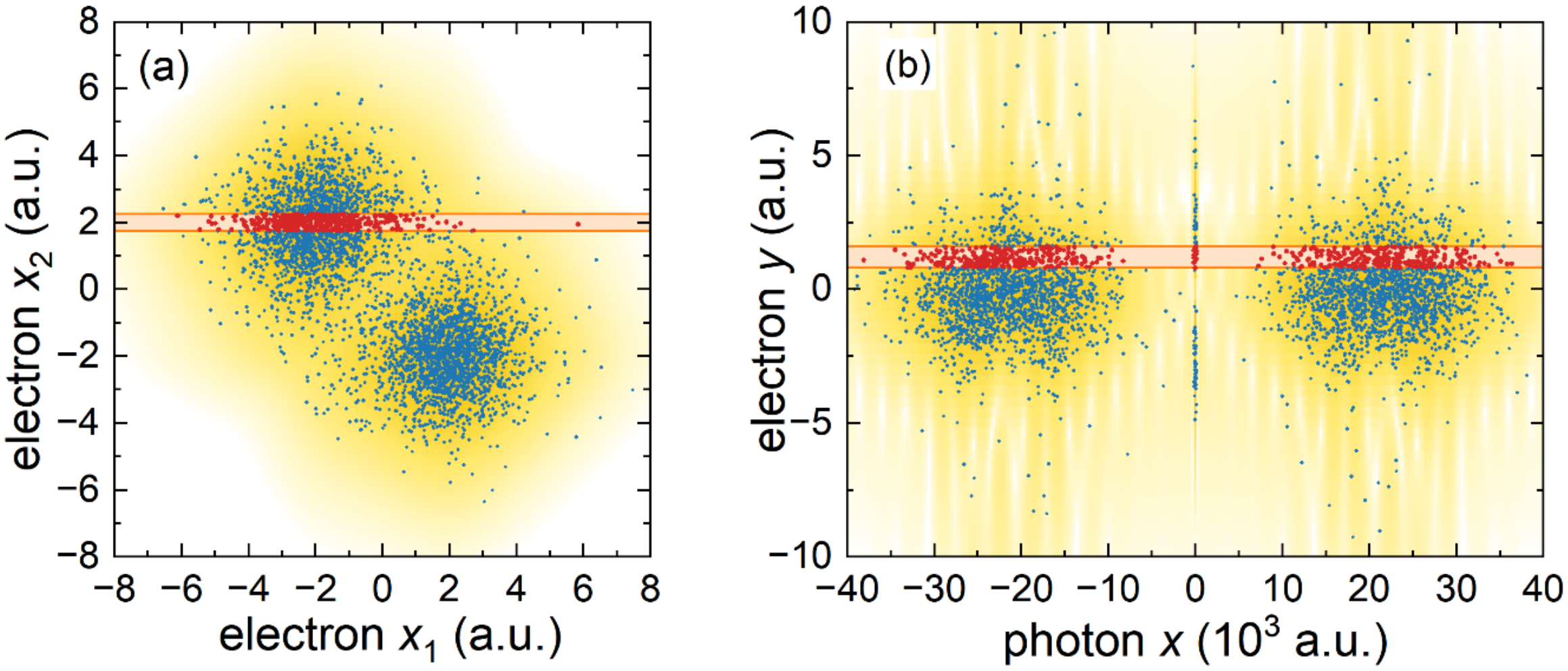

Figure 1. The strip construction. (a) Two electrons of a one-dimensional model molecule with the internuclear distance $R = 4$ a.u. (b) An electron of a driven one-dimensional atom and the photon it scatters into a waveguide, at the end of the pulse [10], for the part of the state with one photon. Yellow, the joint probability density $|\Psi|^2$ relative to its maximum on a logarithmic scale; blue dots, 4000 walkers sampled from it; shaded band, one strip of particle $i$, of width 0.5 a.u. in (a) and 0.8 a.u. in (b); red dots, the walkers in the strip.

The strip selects particle $i$ but leaves its marginal waves whole, so that its effect on the state is an operation on the partner. With the probability that particle $i$ lies in strip $m$ given the partner at $x_j$,

$$E_m\left(x_j\right) = \frac{1}{n_j\left(x_j\right)} \int_m |\Psi\left(x, x_j\right)|^2 \, dx = \frac{P_m \, p_m\left(x_j\right)}{n_j\left(x_j\right)} \tag{4}$$

Eq. (3) reads $P_m \rho_m\left(x, x'\right) = \int E_m\left(x_j\right) \Psi\left(x, x_j\right) \Psi^*\left(x', x_j\right) dx_j$. The filters $E_m\left(x_j\right)$ multiply the wave function at the partner position, lie between zero and one and add up to unity. The strip density matrix is therefore the reduced density matrix of particle $i$ in the normalized wave function $E_m(x_j)^{1/2} \Psi\left(x, x_j\right) / P_m^{1/2}$, the state of the system after the outcome $m$ of a generalized measurement on the partner [15, 17]. Since $E_m$ is built from the state itself, this reading is a mathematical equivalence rather than the description of a fixed apparatus. The entropy $S_m = -\mathrm{Tr}\, \rho_m \ln \rho_m$ is thus the entanglement between particle $i$, selected by the strip, and its whole partner in this filtered state, not a part of the global entanglement located inside the strip. Since the $E_m$ add up to unity, we have,

$$\sum_m P_m \, \rho_m = \rho_i \tag{5}$$

for any division into strips. For the walker form (2) Eq. (5) holds by construction, since the strip averages add up to the average over all walkers, and a guide-wave ensemble is tested instead by comparing the diagonal of this average with the density of the walkers or with an exact reduced density matrix. Furthermore, the decomposition of the entropy derived below uses only this average and holds for any ensemble of marginal waves, while its reading as a measurement on the partner requires the exact marginal waves.

## 3. Entanglement and information of a strip

Eq. (5) gives

$$S(\rho_i) = \sum_m P_m \, S_m + \chi, \quad \chi = S\left( \sum_m P_m \rho_m \right) - \sum_m P_m S(\rho_m) \tag{6}$$

where $\chi$, non-negative by the concavity of the von Neumann entropy, is the Holevo quantity of the ensemble $\{P_m, \rho_m\}$ [11] and $S(\rho_i)$ is the entanglement entropy between particle $i$ and its partner. With the relative entropy of the strip state to the reduced one, which we call the strip information,

$$D_m = D(\rho_m \,\|\, \rho_i) = \mathrm{Tr}\, \rho_m \ln \rho_m - \mathrm{Tr}\, \rho_m \ln \rho_i \geq 0 \tag{7}$$

Eq. (5) gives $\chi = \sum_m P_m D_m$ [12], and

$$S(\rho_i) = \sum_m P_m (S_m + D_m), \quad S_m + D_m = -\mathrm{Tr}\, \rho_m \ln \rho_i \tag{8}$$

Each strip contributes the entanglement it retains, $S_m$, and the information it carries, $D_m$, which measures how far the strip state can be distinguished from the reduced density matrix $\rho_i$ of Eq. (1), the state of particle $i$ without the selection by the strip. Their weighted sum is exactly the global entropy, while the strip entropies alone average to $S(\rho_i) - \chi$. Since $\chi$ is the Holevo quantity of the ensemble $\{P_m, \rho_m\}$, it is also the mutual information between particle $i$ and the strip label $m$, assigned with the probability $E_m(x_j)$ for the partner at $x_j$. Here and below, the conversion of entanglement into information refers to this decomposition of the entropy among conditional states, not to a dynamical transformation of entanglement into a classical resource. Four consequences follow.

(a) Bounds. Since all terms of Eq. (6) are non-negative, $P_m S_m \leq S(\rho_i)$. Eq. (5) also gives $P_m \rho_m \leq \rho_i$, and since the logarithm is operator monotone, $\ln(\rho_m + \epsilon) \leq \ln(\rho_i + \epsilon P_m) - \ln P_m$ for every $\epsilon > 0$, which for $\epsilon \rightarrow 0$ gives $\mathrm{Tr}\, \rho_m \ln \rho_m \leq \mathrm{Tr}\, \rho_m \ln \rho_i - \ln P_m$. Hence

$$S_m \leq \frac{S\left(\rho_i\right)}{P_m}, \quad D_m \leq -\ln P_m \tag{9}$$

A strip entropy $k$ times the global value requires $P_m \leq 1/k$, and an information $D_m$ requires $P_m \leq e^{-D_m}$. Large values are thus possible only in improbable strips, while whether they occur there is decided by the state (see Section 4). The first bound is that of Ref. [16] on the probability with which a local operation raises the entanglement of a pure state, applied to the filters $E_m$. When the filter is realized, a strip with $S_m > S\left(\rho_i\right)$ yields with the probability $P_m$ a state more entangled than the initial one, as in the concentration of entanglement by local filtering [25, 26], with $E_m$ fixed by the state rather than chosen to maximize the gain. Averaged over the outcomes the filters lose the entanglement $\chi$, the correlation measure of Ref. [17] for the measurement $\left\{E_m\right\}$.

(b) Classical bound. The map $x_j \mapsto \psi(x|x_j)\psi^*(x'|x_j)$ of Eq. (3) takes $p_m$ to $\rho_m$ and $n_j$ to $\rho_i$, and the relative entropy does not increase under such a map [18, 19], so that

$$D_m \leq \int p_m\left(x_j\right) \ln \frac{p_m\left(x_j\right)}{n_j\left(x_j\right)} dx_j, \quad \chi \leq I_{\mathrm{cl}} = \sum_m P_m \int p_m\left(x_j\right) \ln \frac{p_m\left(x_j\right)}{n_j\left(x_j\right)} dx_j \tag{10}$$

where $I_{\mathrm{cl}}$, the classical mutual information between the strip label and the position of the partner, follows from the joint position density alone. The strip information is thus large only when the strip correlates with the position of the partner, $p_m \neq n_j$, and the marginal waves at the selected partner positions are distinguishable from those at the others. The bound is reached, for example, when the partner positions fall into classes whose marginal waves are orthogonal between the classes and within which $p_m / n_j$ is the same for every strip. Since $I_{\mathrm{cl}}$ is the information about the strip label obtained by measuring the partner position, it is bounded by the Holevo quantity of the partner states $\sigma_m\left(x_j, x_j'\right) = P_m^{-1} \int_m \Psi\left(x, x_j\right) \Psi^*\left(x, x_j'\right) dx$ that go with strip $m$, and thus by $S\left(\rho_j\right) = S\left(\rho_i\right)$, with $\rho_j$ the reduced density matrix of the whole partner. The fraction of the entanglement turned into information, $\chi / S\left(\rho_i\right)$, is therefore the product of $I_{\mathrm{cl}} / S\left(\rho_i\right)$, the share of the entanglement mirrored in the correlation of the positions, and $\chi / I_{\mathrm{cl}}$, the share of this correlation that reaches the quantum state, which for $I_{\mathrm{cl}} > 0$ lies between zero and one.

(c) Equality with the global entropy. If $p_m = n_j$, then $\rho_m = \rho_i$, $S_m = S\left(\rho_i\right)$ and $D_m = 0$. A particle found where its partner stays distributed as in the marginal density keeps the whole entanglement, as found with guide waves at the midpoint between the nuclei of a symmetric molecule, for the linear entropy [8] and the von Neumann entropy [9].

(d) Resolution. Dividing a strip further makes its density matrix a mixture of the finer ones, so that the average strip entropy decreases and $\chi$ grows, toward the narrow-strip limit $\int n_i\left(x\right) S\left(x\right) dx$. Here $S\left(x\right)$ is the entropy of $\rho_x\left(u, u'\right) = \int p(x_j|x)\psi(u|x_j)\psi^*(u'|x_j) dx_j$, with $p(x_j|x) = |\Psi\left(x, x_j\right)|^2 / n_i\left(x\right)$, the density matrix of a strip shrunk to the point $x$, where this state is well defined. A map of strip entropies refers to a stated strip width.

The relations (6) to (10) and $I_{\mathrm{cl}} \leq S(\rho_i)$ are standard consequences of the Holevo decomposition, of local filtering and of data processing [11, 12, 16, 18, 19]. The strips add a filter given by the state itself, which turns them into maps in space, and with it the information, which the earlier maps of the local entropy [7, 8, 9, 10] did not include. Only together with the information do the strip entropies, weighted with the strip probabilities, add up to the global entropy, so that a map tells where the entanglement is kept and where it is spent, while a strip without information keeps exactly the global entropy, as at the midpoint of the molecule (property (c)). The information also tells why a strip entropy is low. A low strip entropy with a low information marks weak entanglement, as in the helium atom, whereas with a high information it marks entanglement that the selection has turned into knowledge about the partner, as at the nuclei of the stretched molecule. Finally, it connects the maps to position measurements. The classical correlation $I_{\mathrm{cl}}$ follows from the joint position density alone and bounds the entanglement of a pure state from below, while $\chi \leq I_{\mathrm{cl}}$ shows how much of this measured correlation the quantum state carries. For the helium atom of Section 4 the positions of the two electrons are clearly correlated, but the information is more than ten times smaller than this correlation, so that the correlation is almost entirely lost in the overlap of the marginal waves.

A different construction is the localized partial trace of Lo Franco and Compagno for identical particles [27], equivalent to a partial trace over a local one-particle basis in second quantization [28]. There the partner is projected onto one-particle states localized in a region $\Omega$, which for a continuous coordinate cuts its wave function, and the entropy of the resulting state of particle $i$, $\rho_\Omega(x, x') \propto \int_\Omega \Psi(x, x_j) \Psi^*(x', x_j) dx_j$, is taken as the entanglement $\mathcal{E}_\Omega$ available to operations localized in $\Omega$. This is Eq. (3) with the filter $E_m$ replaced by a projection onto $\Omega$. As $\Omega$ shrinks to a point, $\rho_\Omega$ tends to a single marginal wave and $\mathcal{E}_\Omega$ vanishes, whereas the strip entropy tends to a finite limit (property (d)). Apertures tiling the partner coordinate also add up to unity and satisfy Eqs. (5) and (8), but they cut the wave function of the partner, and $I_{\mathrm{cl}} \leq S(\rho_i)$ does not hold for them. A strip instead is a range of the coordinate of particle $i$ itself, with a filter on the partner fixed by the state, which leaves every marginal wave whole. The localized partial trace aims at internal degrees of freedom made accessible by spatial localization, used for teleportation [29] and realized with photons [30], whereas the strips resolve the entanglement of the positions themselves. For the stretched molecule of Section 4 the two pictures agree, since the strips keep its entanglement only at the midpoint, where the orbitals at the two nuclei overlap, and turn it elsewhere into information about the nucleus of the partner.

## 4. Conversion and concentration: a molecule and an electron–photon pair

Figure 2 shows the strip entropy and the strip information against the strip centre, for the two electrons of a one-dimensional molecule (a, b) and for an electron and the photon it scatters into a waveguide, with strips of the electron (c) and of the photon (d), all computed with Eq. (3) from the exact states. On the grid of each wave function, Eq. (3) is a sum of projectors on the marginal waves at the grid points of the partner, each weighted with the probability that the partner is found there and particle $i$ in the strip, so that the grid points take the place of the walkers of Eq. (2) with exact weights. $S_m$ and $D_m$ then follow from the eigenvalues of $\rho_m$ and from Eq. (7). In each panel the blue line gives the strip entropy, the red line the strip information and the dashed line the global entropy, while the grey line shows how probable each strip is. We use atomic units.

***Two electrons in a molecule***. For $H = \left(p_1^2 + p_2^2\right)/2 + V\left(x_1\right) + V\left(x_2\right) + [(x_1 - x_2)^2 + 1]^{-1/2}$ with $V\left(x\right) = -[(x - R/2)^2 + 1]^{-1/2} - [(x + R/2)^2 + 1]^{-1/2}$ we compute the spatially symmetric ground state (opposite spins) by split-operator propagation in imaginary time on a grid of $256 \times 256$ points over $30$ a.u. At $R = 0$ this is the one-dimensional helium atom. As the bond is stretched, the global entropy grows from a small value for $R = 0$ toward $\ln 2$ for $R = 6$ (dashed lines in Figure 2a, b), since the spatial factor approaches a symmetrized product of two orthogonal orbitals at the two nuclei, whose reduced state is an equal mixture of the two. The entropies refer to the spatial factor of the singlet, since the spin factor adds its own entropy, the same for the global and for every strip entropy, and leaves $D_m$ unchanged. They are entropies of the one-electron spatial reduced state, not an operational measure of the entanglement between two distinguishable particles. In the stretched limit this spatial factor, taken separately, is not counted as entangled under the usual convention for identical particles [31], and the information about the partner then uses the nuclei as labels for the electrons. In the atom the blue line stays close to the dashed line and the red line near zero, so that a strip keeps nearly all of the entanglement and reveals almost nothing about the partner (Figure 2a).

At $R = 6$ the picture is reversed (Figure 2b). Near the nuclei, where the electron is mostly found, the red line rises close to $\ln 2$, one bit of information about which nucleus holds the partner, while the blue line falls almost to zero. Only at the midpoint, which leaves the nucleus of the partner undetermined, does the blue line reach the dashed line while the red line drops to zero, as property (c) gives. Summed over the strips, the information grows from a few percent of the entanglement in the atom to $90\%$ at $R = 6$.

The classical bound (10) shows how this information arises. Its conditional density $p_m$, multiplied by $P_m$, is the pair density integrated over the strip, from which the domain-averaged Fermi holes of quantum chemistry are built [32, 33]. As the bond is stretched, the positions mirror more of the entanglement, and more of their correlation reaches the quantum state. In the atom the marginal waves for different partner positions overlap strongly, and only $8\%$ of the positional correlation reaches the quantum state, whereas in the stretched molecule the marginal waves for the partner at the left and at the right nucleus are nearly orthogonal, and $95\%$ of it does. The breaking of the bond is thus seen in the strips as the conversion of the entanglement into classical information about the position of the other electron, while the global entropy only grows toward $\ln 2$.

***An electron and a scattered photon***. For an electron in a one-dimensional atom driven by a short pulse and coupled to a waveguide, the state is a superposition of a component without a photon and a one-photon component, functions of the electron coordinate $y$ and, for the latter, of the photon coordinate $x$ [10]. Atom–photon entanglement with the photon described in space was studied earlier for spontaneous emission [34, 35]. The soft-core atom sits in a single-mode waveguide with an enhanced coupling, fixed by the decay rate $0.01$ a.u. of its first excited state into the guide, and is driven by a Gaussian pulse of peak intensity $10^{14}$ W/cm $^2$, duration $2.24$ fs and wavelength $134$ nm, in the length gauge and truncated at one photon [10]. The coupling is about six orders of magnitude stronger than for an atom in free space, and at the end of the pulse the one-photon component holds about a fifth of the probability, so that the results refer to this model. As in Ref. [10], the dressed ground state is found by imaginary-time propagation and is then propagated in real time through the pulse, at the end of which the strips are evaluated. The photon number of a bound state depends on the gauge [10], so that the one-photon component of the dressed ground state used below refers to the length gauge, while the scattered packets far from the atom, as asymptotic observables, are expected not to depend on it. At the end of the pulse the photon has left the atom in two packets, one to the left and one to the right, which appear as the two clouds of walkers in Figure 1b. For the electron strips the partner is the photon, with one discrete value for the component without a photon, and for the photon strips this component is one more strip, which holds most of the probability and is not shown in Figure 2d. Its strip entropy lies below the global value, and since it holds most of the probability, the strips with a photon can all lie above it. The photon coordinate is that of the photon number amplitude [36], which cannot be strictly localized [37], and a fraction $7 \times 10^{-4}$ of the one-photon probability lies outside the light cone $|x| > ct$, which the cutoff $P_m \geq 2 \times 10^{-4}$ of Figure 2d leaves out. The photon strips are therefore a diagnostic within the chosen representation of the field rather than a map of a measurement of the photon position.

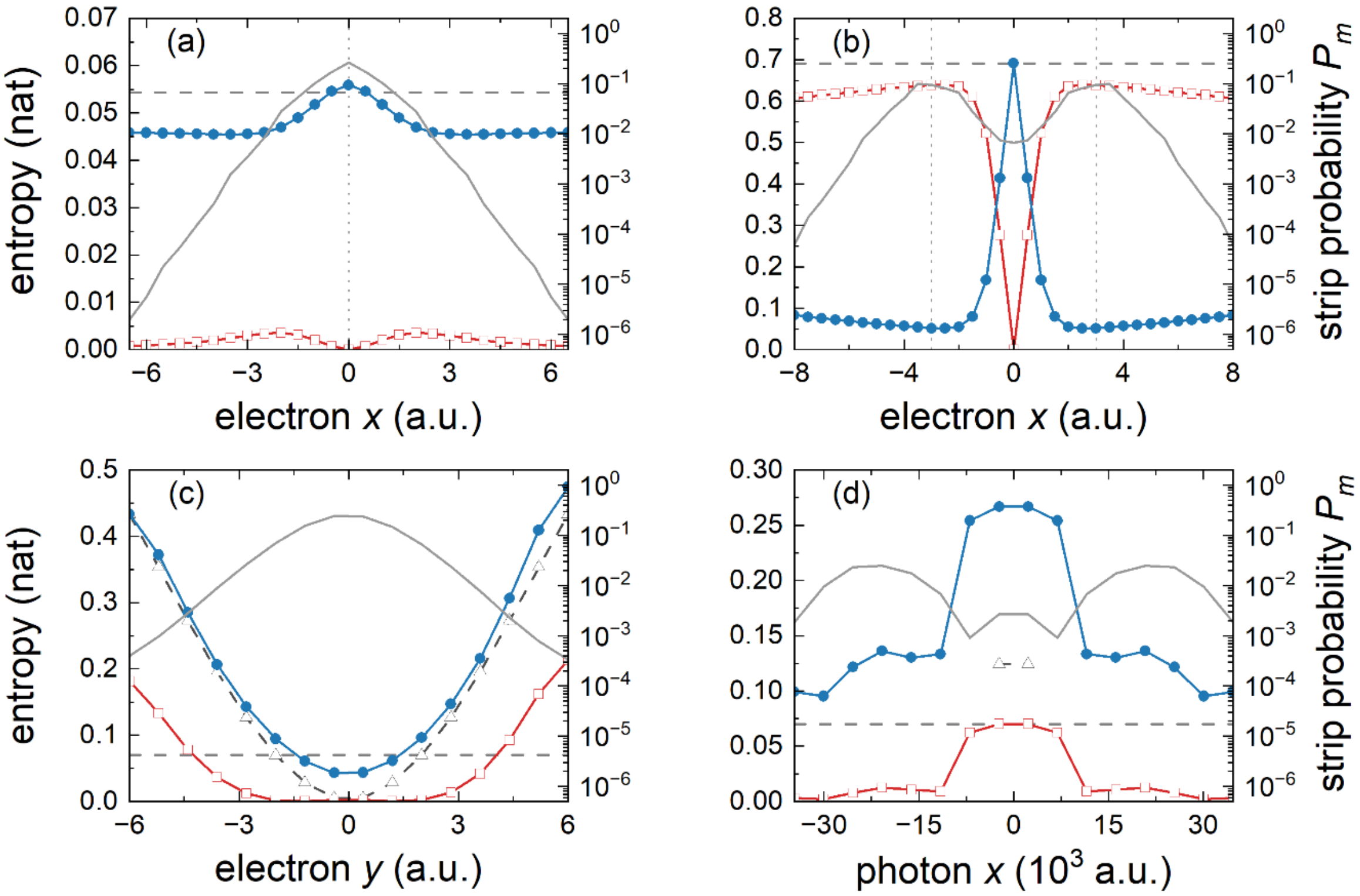

Figure 2. Strip entropy $S_m$ (blue, filled circles) and strip information $D_m$ (red, open squares), on the left axis, and strip probability $P_m$ (grey line, logarithmic right axis) against the strip centre; dashed grey lines, the global entropy $S(\rho_i)$. (a, b) Strips of one electron of the molecule at $R = 0$ and $R = 6$ a.u., 33 strips; dotted vertical lines mark the nuclei. (c, d) Electron strips of width $0.8$ a.u. and photon strips of width $4.6 \times 10^3$ a.u. of the atom in the waveguide at the end of the pulse; dark grey dashed lines with open triangles, strip entropy of the dressed ground state before the pulse. Strips with $P_m < 10^{-6}$ (a, b), $3 \times 10^{-4}$ (c) and $2 \times 10^{-4}$ (d) are omitted, as is the domain without a photon in (d). In all panels, Eq. (8) summed over the strips reproduces the global entropy within $3 \times 10^{-7}$ ($6 \times 10^{-5}$ at $R = 6$).

The strips of this pair behave in the opposite way. In Figure 2d the blue line lies above the dashed line in both packets and rises several times higher between them, where the grey line shows that the photon is rarely found, while the red line stays well below it, so that a photon found anywhere is more entangled with the electron than on average and reveals little about it. In Figure 2c the blue line lies slightly below the dashed line near the nucleus, where the electron is mostly found, and rises steeply far from it, up to nearly seven times the global value, again with the red line well below it. In Figure 1b the red walkers of an electron strip have their photon in both packets and at the atom, so that the strip does not select where the photon is. Much of this pattern is already present in the dressed ground state before the pulse (dark grey dashed lines in Figure 2c, d), where it comes from the virtual one-photon component and, like that component, depends on the gauge, and the pulse adds the scattered packets and raises the entanglement near the nucleus and at the atom. Selecting the photon in a packet, or the electron far from the nucleus, thus concentrates the entanglement instead of converting it into information, as the bound (9) allows in improbable strips. Summed over the strips, only about 5% of the entanglement turns into information, against 90% in the stretched molecule.

The opposite trends of $S_m$ and $D_m$ in Figure 2a, b and their common trends in Figure 2c, d follow from Eq. (8) in the natural orbitals $\phi_k$ of particle $i$, $\rho_i(x, x') = \sum_k \lambda_k \phi_k(x) \phi_k^*(x')$, with the Schmidt weights $\lambda_k$ (for the photon, natural modes that mix the states without and with a photon). A strip gives the orbital $k$ the local weight $q_{mk} = \iint \phi_k^*(x) \rho_m(x, x') \phi_k(x') \, dx \, dx'$, with $\sum_m P_m q_{mk} = \lambda_k$ by Eq. (5), and Eq. (8) reads

$$S_m + D_m = \sum_k q_{mk} \, \varepsilon_k, \quad \varepsilon_k = -\ln \lambda_k \tag{11}$$

If a strip leaves the weights at their global values, the right-hand side stays at $S(\rho_i)$, and the strip gains information only through coherence between the natural orbitals [38], which lowers its entropy by the same amount. A shift of the weights toward weakly occupied natural orbitals instead raises the right-hand side and can raise both. In the stretched molecule a strip at one nucleus selects a coherent superposition of the two leading natural orbitals, the even and the odd combination of the orbitals at the two nuclei, whose weights it hardly changes, so that the blue and red lines of Figure 2b mirror each other. For the electron and the photon the filters $E_m$ do not connect the states without and with a photon, and a strip far from the nucleus raises the weight of the weakly occupied second natural orbital, so that the blue and red lines of Figure 2c grow together, while the photon strips of Figure 2d are discussed below. The position of an electron of the molecule thus selects superpositions of the natural orbitals, while the positions of the electron and the photon select among them.

Subtracting $S(\rho_i) = \sum_k \lambda_k \varepsilon_k$ from Eq. (11) gives

$$S_m - S(\rho_i) = \sum_k (q_{mk} - \lambda_k)\varepsilon_k - D_m \tag{12}$$

so that the strip entropy lies above the global value where the shift of the local weights toward weakly occupied natural orbitals outweighs the information, as for the electron far from the nucleus, and meets it where the two balance (Figure 2c).

A strip entropy far above the global value therefore needs local weight in weakly occupied natural orbitals, and since $q_{mk} \leq \lambda_k / P_m$ by Eq. (5), such an orbital can compete with the leading one only in strips whose probability is of the order of its global weight or smaller. If the state has two components with disjoint supports in the partner variable, such as the components without and with a photon, and the states of particle $i$ in them have orthogonal supports, the strip state is a mixture with the weight $w_m$ of the weaker component in the strip, and

$$S_m \geq h(w_m) = -w_m \ln w_m - (1 - w_m)\ln(1 - w_m) \tag{13}$$

A component that is weak in the global state thus raises the strip entropy wherever it becomes comparable with the other one, however rarely the strip is visited. This happens in the dressed ground state of the atom (dark grey triangles in Figure 2c). Its virtual one-photon component carries less than one percent of the probability, its electron wave, the second natural orbital, has the opposite parity, and it grows with the lever arm $y$ of the length-gauge coupling. Far from the nucleus, where the electron is very rarely found, it becomes as large as the component without a photon. Within the range of Figure 2c the strip entropy differs from $h(w_m)$ by less than $0.002$, and farther out, at strip probabilities near $10^{-8}$, both reach $\ln 2$. The large strip entropy at low density is thus a property of the state, within the one-photon truncation and the length gauge of the model. At the end of the pulse the rise of the blue line in Figure 2c far from the nucleus has the same origin, in the part of the one-photon component in which an electron wave of opposite parity goes with other photon waves. For the photon this part is largest between the packets, where the blue line of Figure 2d is highest, but its photon waves overlap those of the rest, so that the photon position reveals little and the red line stays low. In helium, by contrast, an electron far from the nucleus leaves its partner in the ground state of the ion, and the blue line of Figure 2a falls slightly below the dashed line. With walkers that carry the exact marginal waves, Eq. (2) is an unbiased estimate of $\rho_m$, so that by the concavity of the entropy a finite sample can only underestimate $S_m$ on average.

## 5. Measuring the strip maps

The molecule and the electron with its photon of Section 4 are models. For the molecule the counterpart is a pair of atoms in a double well, imaged atom by atom. For the electron and its photon a strip would need a graded filter on one of the two particles, followed by a detector that does not resolve its position, while the other particle is left whole, which is impractical for an electron bound in an atom. Both steps are however standard for photon pairs from parametric down-conversion, in which a pump photon splits into two photons that are created together and correlated in position, as an atom and the photon it emits are, the two processes being described by the same theory of two-particle break-up [35]. Pumped by two separated spots, such a pair shows the same effect as Figure 2d, a strip entropy that peaks in the sparsely populated region between the two main maxima of the density, here the gap between the spots. For the atom pair a strip is thus a selection of measured position pairs, as in Eq. (2), and for the photon pair a filter on the partner, as in Eq. (4), which leaves particle $i$ whole in the state $\rho_m$.

In both cases the filters $E_m$, the strip probabilities $P_m$ and the classical correlation $I_{\mathrm{cl}}$ of Eq. (10) follow from the joint position density alone, while the strip entropy and the strip information need in addition the coherences of the partner. For a pure state, $\rho_m$ and the reduced density matrix $E_m^{1/2} \rho_j E_m^{1/2} / P_m$ of the partner in the filtered state have the same nonzero eigenvalues, and the Schmidt decomposition of $\Psi$ gives

$$S_m = S\left(E_m^{1/2} \rho_j \, E_m^{1/2} / P_m\right), \qquad P_m\left(S_m + D_m\right) = \mathrm{Tr}\left[E_m \, \rho_j \left(-\ln \rho_j\right)\right] \tag{14}$$

with $\rho_j$ the reduced density matrix of the partner, so that the strip entropy and the strip information follow from the filter and the state of the partner alone.

For two atoms distinguishable by their spin in the ground state of a double well, each shot gives one sample of $|\Psi|^2$, and a strip collects the shots in which one atom is found in its range. Such a ground state is nodeless and real, so that its wave function is the square root of the joint position density, and with the transverse motion frozen and an imaging resolution below the strip width the shots alone give the whole maps, without any phase measurement. When the repulsion keeps one atom in each well, the state takes the symmetrized form of the stretched molecule, and the maps would show nearly one bit of information at the wells and the whole entanglement at the barrier, as in Figure 2b. Both atoms of such a pair have been detected in every shot as to the well each occupies [20], and both atoms of a pair in a single trap have been imaged in real space [21].

For photon pairs the filter can be applied directly. The two photons, created in a nonlinear crystal, are called the signal and the idler. The strip is defined on the signal photon, which plays the role of particle $i$, but no measurement is made on the signal in its strip. The strip only defines the filter, which is applied to the idler. If the idler passes a graded filter with the intensity transmission $E_m\left(x_j\right)$ and is then registered by a detector that does not resolve its position, the signal photon recorded in coincidence, called heralded, is left whole in the state $\rho_m$, and a fraction $P_m$ of the pairs is heralded. The entropy of the heralded photon is $S_m$. Measured for all strips, the heralded states must add up as in Eq. (5), and their entropies and informations as in Eq. (8), which tests the filters and the heralded states directly. If instead the idler is measured after the filter together with the signal, the pairs in which it passed are in the pure filtered state $E_m^{1/2} \Psi / P_m^{1/2}$, whose entanglement is $S_m$, and the filter of a strip in which the map shows $S_m > S\left(\rho_i\right)$ concentrates the entanglement of the selected pairs as in local filtering [25, 26], with a success probability $P_m$ limited by the bound (9). A sharp slit on the idler instead cuts its wave function, and the coherence of the heralded photon then rises toward unity as the slit is narrowed [22]. Biphoton states imaged in amplitude and phase [39] provide the wave function from which Eq. (3) gives the strip density matrices, to be compared with the heralded states, while the filter needs only the joint position density.

As an example we take the transverse state of a photon pair from degenerate, collinear type-I down-conversion in one transverse dimension, for monochromatic photons, in the paraxial approximation and without walk-off, $\Psi(q_\mathrm{s}, q_\mathrm{i}) = \tilde{v}(q_\mathrm{s} + q_\mathrm{i})\,\mathrm{sinc}[\ell(q_\mathrm{s} - q_\mathrm{i})^2 / 4K]$ [40, Eqs. (57) and (59)], whose transverse entanglement was analysed in Ref. [41], with the angular spectrum $\tilde{v}$ of the pump, a crystal of length $\ell = 2$ mm, the wave number $K$ of the pump inside it for a wavelength of $405$ nm and a refractive index of $1.66$, and a collection aperture $\exp\left[-\left(q_\mathrm{s}^2 + q_\mathrm{i}^2\right)/2q_c^2\right]$, $q_c = 1\,\mu m^{-1}$. The subscripts $\mathrm{s}$ and $\mathrm{i}$ label the signal and the idler. We use the transverse positions $x_\mathrm{s}$, $x_\mathrm{i}$ in the centre plane of the crystal, where the two-photon amplitude, the Fourier transform of $\Psi(q_\mathrm{s}, q_\mathrm{i})$, carries no propagation phase, so that the filter acts in an image of this plane. We evaluate $\Psi(q_\mathrm{s}, q_\mathrm{i})$ on a grid of $512 \times 512$ points and obtain $\Psi(x_\mathrm{s}, x_\mathrm{i})$ by fast Fourier transform [40], and compute the strips numerically on the grid, as in Section 4. The pump consists of two spots of waist $25\,\mu$m centred at $\pm 60\,\mu$m.

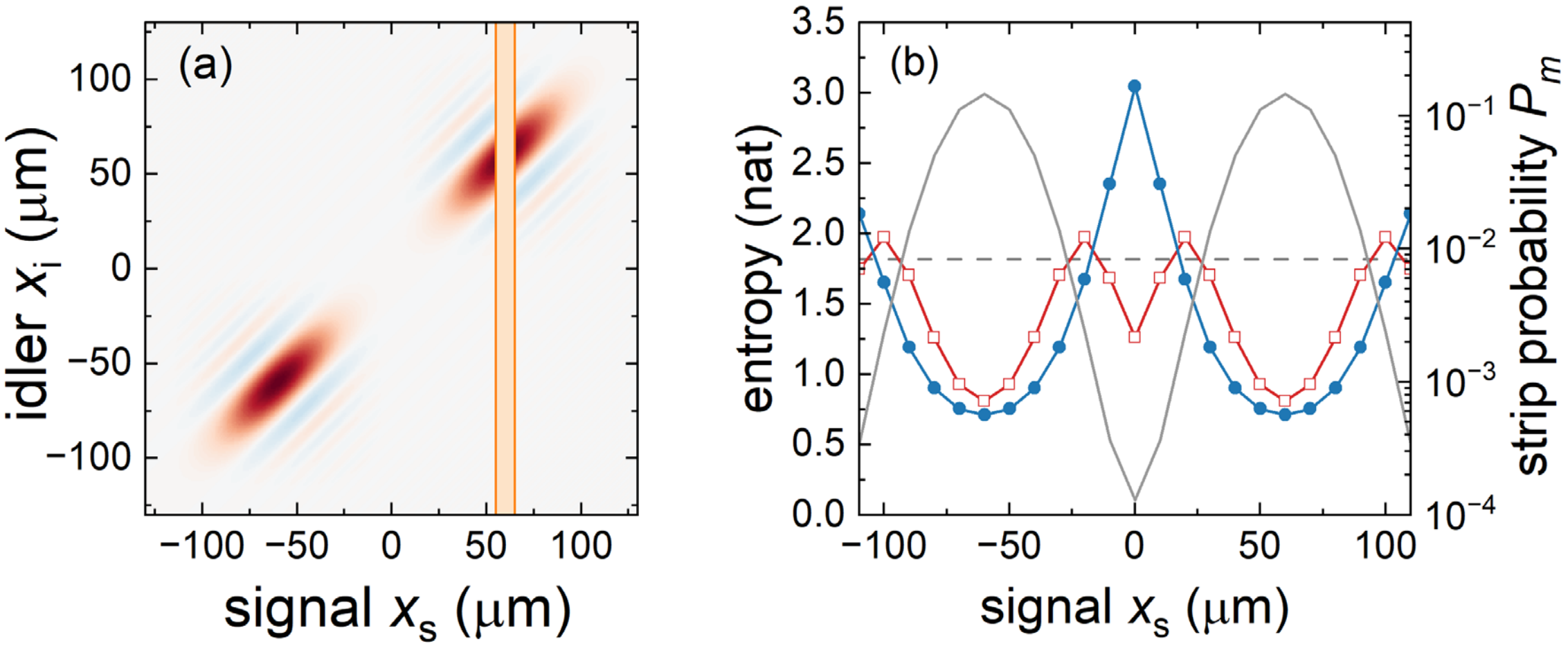

Figure 3. Transverse state of a photon pair from degenerate type-I parametric down-conversion, pump wavelength $405$ nm, crystal length $\ell = 2$ mm, collection aperture $q_c = 1\,\mu m^{-1}$, one transverse dimension, pump of two spots of waist $25\,\mu m$ centered at $\pm 60\,\mu m$. (a) $\mathrm{Re}\,\Psi(x_\mathrm{s}, x_\mathrm{i})$ against the transverse positions of the signal and the idler in the center plane of the crystal, red positive, blue negative; shaded band, the strip of $10\,\mu m$ at the center of the right spot. (b) Strips of $10\,\mu$m on the signal, with the filters $E_m$ on the idler, computed numerically on the two-dimensional grid of (a) without walkers: strip entropy $S_m$ (blue line, filled circles), strip information $D_m$ (red line, open squares), global entropy $1.82$ (dashed grey line) and strip probability $P_m$ (grey line, logarithmic right axis) against the strip center; strips with $P_m < 10^{-4}$ are omitted.

As Figure 3a shows, the two photons of a pair are created close to each other, $x_\mathrm{s} \approx x_\mathrm{i}$, within the two spots. In Figure 3b the blue line of the strip entropy is lowest at the centers of the spots, where the grey line shows that most pairs are found, and rises above the dashed line of the global entropy toward the dark gap between the spots, while the red line of the information remains of similar size. A signal photon found in the gap belongs to a pair whose idler lies with nearly equal probability on either side, so that the two sides are balanced, as are the two components of the dressed atom far from the nucleus (see Section 4). The pairs found in the gap come from the slowly decaying tails of the sinc factor of the phase matching. With the Gaussian approximation of this factor [41] the gap strip falls below the global value, whereas in a simple model of photons with a relative bandwidth of up to ten percent its factor decreases only to about $1.5$. The central strip of $10\,\mu\mathrm{m}$ in the gap keeps $1.68$ times the global entropy, with a heralding probability of $1.3 \times 10^{-4}$. A graded filter with the transmission $E_m$ of this strip, applied to the idler, would therefore concentrate the entanglement of these pairs, as an idealized post-selected result for ideal filters and detectors, with only about one pair in $10^4$ heralded as the main practical limit.

Experiments usually give purities rather than von Neumann entropies [42]. With the linear entropy $L(\rho) = 1 - \mathrm{Tr}\,\rho^2$, Eq. (5) gives the exact quadratic counterpart of Eqs. (6) and (8),

$$L(\rho_i) = \sum_m P_m\, L(\rho_m) + \sum_m P_m\, \mathrm{Tr}\,(\rho_m - \rho_i)^2 \tag{15}$$

The second sum, an average squared Hilbert–Schmidt distance, takes the place of the information. It is the Holevo quantity of the linear entropy, called the quadratic Holevo quantity in Ref. [43] and, for the weights $P_m$, the general quantum Jensen divergence of order two in Ref. [44]. For a pure state every term of Eq. (15) follows from the filters and the squared moduli of the coherences of the partner, since $P_m^2\, \mathrm{Tr}\,\rho_m^2 = \iint E_m(x_j)\, E_m(x_j')\, |\rho_j(x_j, x_j')|^2\, dx_j\, dx_j'$, so that the purity maps need no phase information.

The purity of a heralded photon can be obtained from the visibility of Hong–Ou–Mandel interference between heralded photons from two identical, independent sources, as done for their spectral purity [45, 46, 47]. The same interference between a photon heralded through the filter and one heralded without it gives the overlap $\mathrm{Tr}\,\rho_m \rho_i$ [46], provided the two photons are otherwise indistinguishable in spectrum, arrival time and polarization, so that two purities and one overlap give the quadratic information $\mathrm{Tr}\,(\rho_m - \rho_i)^2$ of Eq. (15), the measurable counterpart of the strip information.

## 6. Conclusions

We have shown that partitioning the coordinate of one particle into strips gives a spatial decomposition of the reduced-state entropy. Each strip selects an ensemble of whole marginal waves through a state-dependent filter acting on the partner, without restricting the spatial support of those waves. The resulting strip density matrices reproduce the reduced density matrix for any strip partition and any number of particles, and for a pure global state with exact marginal waves the von Neumann entropy separates into the average entanglement retained by the conditional states and the Holevo information carried by the strip label. These two contributions provide complementary spatial maps, in which the strip entropy identifies where entanglement persists after conditioning, while the strip information quantifies how distinguishable the conditional state is from the unconditioned one. The information is bounded by the classical mutual information of the joint position distribution, which in turn provides a lower bound to the entanglement entropy of a pure state.

The two maps reveal contrasting ways in which global entanglement is distributed in space. In a stretched molecule, the spatial entanglement is associated predominantly with the correlation between the positions of the electrons near opposite nuclei. Finding one electron near a nucleus therefore provides information about where the other is located, and the corresponding strips carry substantial information but retain little conditional entanglement. Only near the midpoint, where the partner remains spatially undetermined, does the strip retain nearly the full global entropy. In the electron–photon system, by contrast, the entanglement resides predominantly in the correlations between the electron and photon wave components rather than in their positions. Spatial conditioning consequently retains the entanglement and can concentrate it in improbable regions, while providing comparatively little information about the photon position. These examples show why a low strip entropy alone is insufficient to identify weak entanglement, since it can also result from conditioning that makes the partner more predictable.

The large conditional entropies found in rare regions have a specific origin in the structure of the state. They occur when natural orbitals with small weight in the global reduced density matrix acquire a large relative weight in the conditional state. Thus, for a given strip width, their magnitude is a property of the state and not an artefact of sampling, and finite walker samples carrying the exact marginal waves can only underestimate the entropy on average. This also explains why the probability of a strip must be considered alongside its entropy, since a large conditional value in a rarely occupied region can have a small contribution to the global entropy while still revealing structure hidden by the global average.

The construction also connects the maps to experimentally accessible quantities. The strip probabilities, filters and classical position correlations follow from the joint position density. For a nodeless, real ground state of two distinguishable atoms in a double well, atom-pair imaging therefore provides the information needed to reconstruct the complete maps. For photon pairs, a graded filter on the idler heralds the signal photon in the corresponding conditional state; measurements of heralded-state purities and their overlaps can provide the quadratic counterpart of the strip information. These procedures offer complementary routes to measuring the maps and testing the predicted concentration of entanglement.

Although the examples considered here are one-dimensional and involve two particles, the construction is not restricted to either case. In higher dimensions, strips become spatial cells, and the filter acts on the joint configuration of all partner particles. The same ensemble construction can also be implemented within time-dependent quantum Monte Carlo using the guide waves as marginal waves, providing an approximate spatial diagnostic when the full wave function is inaccessible. Its quantitative reliability then depends on how accurately the guide-wave ensemble reproduces the exact reduced density matrix. Extending these maps to their time-dependent evolution is a natural next step.

# Acknowledgments

This research is based upon work supported by the Bulgarian Ministry of Education and Science as a part of the National Roadmap for Research Infrastructure, grant DO1-102/25.06.2025 (ELI ERIC BG), and by the National Science Fund, grant КП-06-Н78/6.